\documentclass[noshowpacs,amsmath,twocolumn,
aps,prb]
{revtex4-1}
\usepackage{setspace}
\usepackage{amsmath}
\usepackage{graphicx}
\usepackage[nearskip,margin = 0pt]{subfig}
\usepackage{subfig}

\usepackage{verbatim}
\usepackage{amsfonts}
\usepackage{amssymb}
\usepackage{epstopdf} 
\usepackage{xcolor}
\usepackage{color}
\DeclareGraphicsExtensions{.pdf,.eps,.png,.jpg,.mps} 
\usepackage{ragged2e}
\usepackage{hyperref}
\hypersetup{
    colorlinks=true,
    linkcolor=blue,
    citecolor=blue,
    filecolor=blue, 
    urlcolor=blue,
}
\usepackage{mathrsfs}

\usepackage{threeparttable}

\begin{document}

\title{
Quantum-limited multi-heterodyne measurements using Moir\'e-synchronized solitons}  
\author{Zihao Wang,$^{1}$ Changrui Liu,$^{1}$ Han Pan,$^{1}$ Yue Hu,$^{2,3}$ Zeying Zhong,$^{2,3}$ Changxi Yang,$^{1}$ Junqiu Liu,$^{2,4}$ and Chengying Bao$^{1,*}$ \\
$^1$State Key Laboratory of Precision Measurement Technology and Instruments, Department of Precision Instruments, Tsinghua University, Beijing 100084, China.\\
$^2$International Quantum Academy, Shenzhen 518048, China.\\
$^3$Shenzhen Institute for Quantum Science and Engineering, Southern University of Science and Technology, Shenzhen 518055, China.\\
$^4$Hefei National Laboratory, University of Science and Technology of China, Hefei 230088, China.\\
Corresponding author:  $^*$cbao@tsinghua.edu.cn 
}

\maketitle
\newcommand{\ts}{\textsuperscript}
\newcommand{\tsb}{\textsubscript}


{\bf 
Photon quantization gives rise to shot-noise, setting the quantum limit of dual-comb multi-heterodyne measurements. When unleashing integrated soliton microcombs for precision measurements, this fundamental limit becomes increasingly critical but has not been realized yet. 
Phase-synchronized solitons without complicated interactions are essential to reach this limit. Here we demonstrate Moir\'e synchronization between two co-pumped microresonators via single-tone coupling and achieved quantum-limited multi-heterodyne measurements for microcombs. Interferograms between the interacting solitons were leveraged to record the transient buildup of Moir\'e synchronization, unveiling discrete soliton tunneling between trapping wells. The Moir\'e synchronized microcavity solitons (MS-MSs) enabled high-precision dual-comb ranging (DCR) and validating theory of quantum-limited precision in DCR using soliton microcombs. We further used the MS-MSs to replace bulky spectrometers to demonstrate dual-comb spectrally resolved interferometry ranging, which measured photonic chip thickness with a record precision of 6 pm at 4 ms. 
Our work establishes a framework for optimizing integrated dual-comb systems towards quantum-limited performance.  
}

Coherent multi-heterodyne measurements using two (or more) optical frequency combs with a slight repetition rate difference ($\delta f_r$) have revolutionized applications spanning from high-precision spectroscopy \cite{Newbury_Optica2016,Picque_NRMP2026dual,Vahala_Science2016,Cundiff_NP2018tri,Picque_Nature2024near}, absolute ranging \cite{Newbury_NP2009rapid,Newbury_Nature2022time,Bao_NC2025nanometric}, clock networking \cite{Newbury_NP2013optical,Newbury_Nature2023quantum,JWPan_Nature2022free} to imaging and holography \cite{Vahala_Optica2019microresonator,Picque_NP2021dual}. Soliton microcombs generated on photonic integrated circuits (PICs) can potentially be mass-produced on wafer-scale, making them well-suited for these dual-comb applications \cite{Kippenberg_NP2014,Kippenberg_Science2018Review,Diddams_Science2020optical}. Multi-heterodyne measurements using microcombs can not only miniaturize the system, but also enhance the performance. For example, the high repetition rate ($f_r$) of microcombs facilitates fast dual-comb measurements \cite{Vahala_Science2016,Kippenberg_Science2018Range}. Soliton interactions within microresonators can be harnessed to achieve phase-synchronized, mutually coherent microcombs passively \cite{Vahala_NP2017Counter,Vahala_Science2019vernier,Vahala_NC2021architecture,Bao_PRX2025rhythmic}, which used to rely upon highly stable optical references and complicated phase-locking circuits to implement for femtosecond laser combs \cite{Newbury_NP2009rapid,Newbury_Optica2016}. 
Our recent work has also shown the high power per microcomb line can enhance the absolute ranging precision \cite{Bao_NC2025nanometric}. In principle, measurement precision of dual-comb systems is fundamentally constrained by photon quantization and shot-noise \cite{Newbury_OE2010sensitivity,Picque_Nature2024near,Newbury_Optica2016,Diddams_Science2025squeezed,Picque_NRMP2026dual}. However, this quantum limit has remained unexplored for dual-microcomb systems yet, to our knowledge. 
Moreover, we recently revealed that multi-tone-coupling within a single microresonator induces rhythmic interactions between counter-propagating (CP) solitons, resulting in complex soliton motions that can hinder their dual-comb applications \cite{Bao_PRAppl2023vernier,Bao_PRX2025rhythmic,Bao_NC2025nanometric}. Therefore, searching for new soliton synchronization mechanisms is essential for building coherent dual-microcomb systems on PICs. To date, most soliton interactions investigated involve multi-tone coupling \cite{Gaeta_NP2018Synchronization,Vahala_NP2021,Bao_PRX2025rhythmic,Vahala_NP2017Counter,Kippenberg_PRX2020formation}. Therefore, exploring new soliton synchronization dynamics can also add to soliton physics, which is critical to many photonic platforms beyond microcombs, including femtosecond lasers \cite{Akhmediev_NP2012}, topological systems \cite{Marandi_Nature2026topological} and mid-infrared semiconductor lasers \cite{Schwarz_Nature2024nozaki}. 

\begin{figure*}[t!]
\begin{centering}
\includegraphics[width=0.95\linewidth]{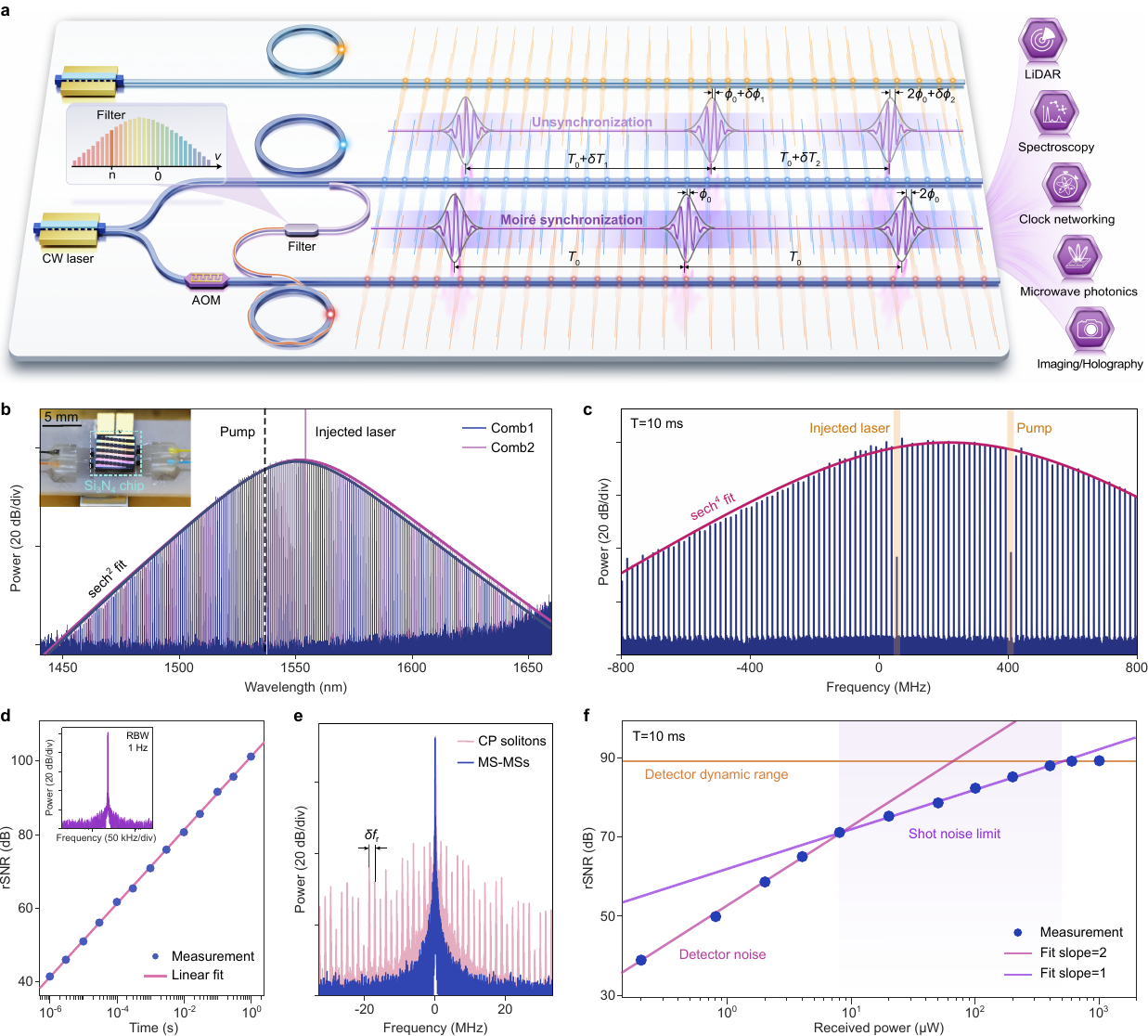}
\captionsetup{singlelinecheck=off, justification = RaggedRight}
\caption{\textbf{Moir\'e synchronization and quantum-limited multi-heterodyne measurement.} \textbf{a,} Concept of Moir\'e synchronization in two co-pumped microresonators with single-tone coupling, which can enable various applications in dual-comb systems. 
\textbf{b,} Optical spectra of the Moir\'e synchronized soliton microcombs. 
\textbf{c,} Multi-heterodyne spectrum of the Moir\'e synchronized soliton microcombs and its sech$^4$ fit. 
\textbf{d,} Signal-to-noise ratio of the peak RF comb line power versus the average noise floor (denoted as rSNR), showing a linear increase with averaging time. The inset shows the zoom in of an RF comb line. 
\textbf{e,} Heterodyne beat spectrum between a comb line and a continuous wave laser, showing a single peak, while this beat shows additional sidebands for CP solitons \cite{Bao_PRX2025rhythmic}.
\textbf{f,} Measured rSNR under different microcomb powers. A linear scaling was observed in the quantum-limited regime. 
} 
\label{Fig1}
\end{centering}
\end{figure*}

\begin{figure*}[t!]
\begin{centering}
\includegraphics[width=0.95\linewidth]{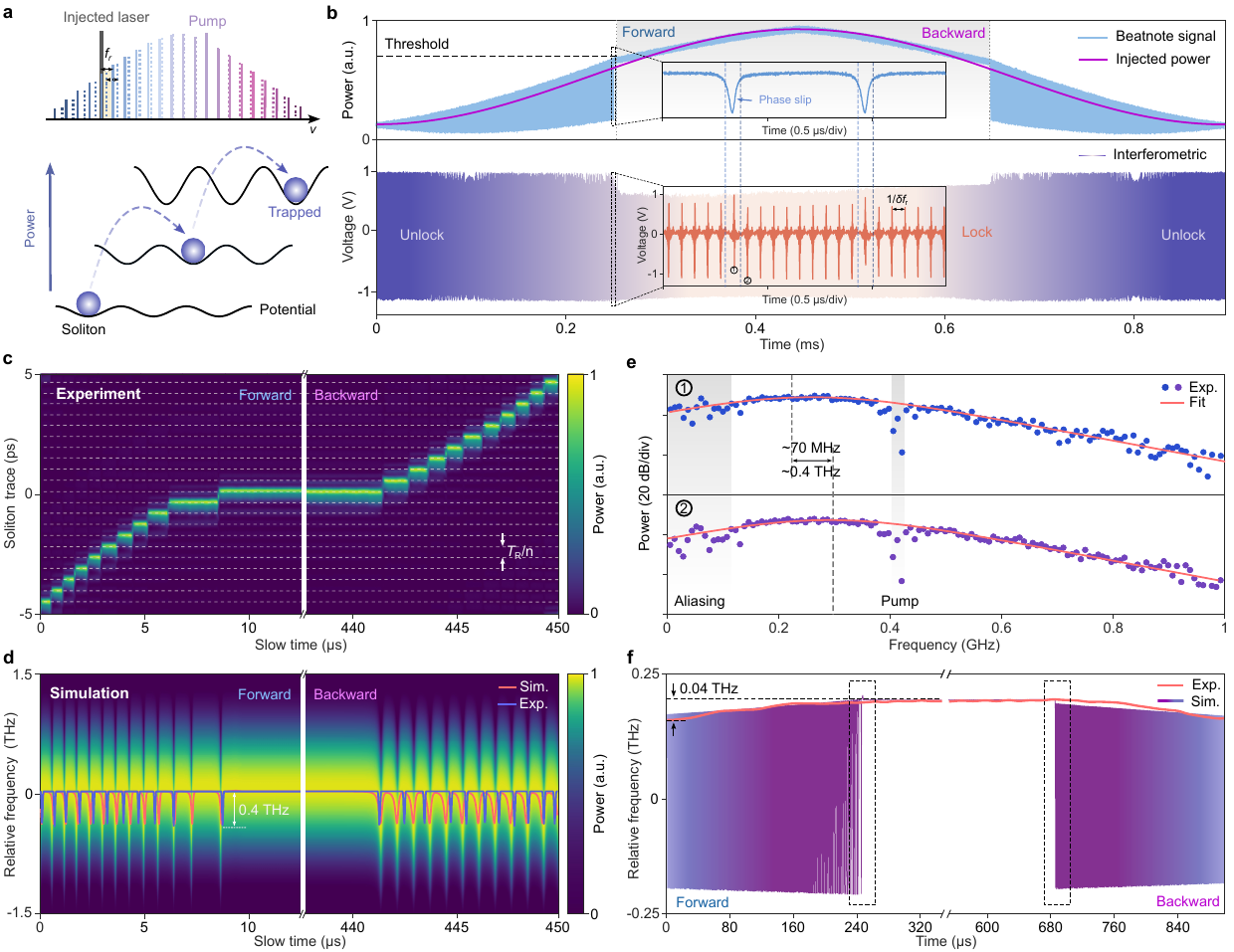}
\captionsetup{singlelinecheck=off, justification = RaggedRight}
\caption{\textbf{Buildup dynamics of Moir\'e synchronization.} 
\textbf{a,} In the presence of single-tone coupling, the soliton adjusts its $f_r$ for phase-synchronization between solitons. When increasing the injection power, solitons can tunnel between adjacent trapping wells.
\textbf{b,} Beat signal between the injection signal and the corresponding microcomb line, while the bottom panel shows the dual-soliton interferogram. The insets show the zoom in of the boxed region.
\textbf{c,} Measured soliton tunneling by a discrete step of 1/$nf_r$. 
\textbf{d,} Simulated spectral dynamics when varying the injection signal power. The red and blue curves represent the simulated and measured spectral centre frequency of the soliton.
\textbf{e,} Dual-comb interferogram measured spectra within and outside the phase-slip regime, showing an optical frequency shift of 0.4 THz.
\textbf{f,} Measured spectral centre frequency shift in the buildup and loss of Moir\'e synchronization with abrupt shifts omitted, in agreement with the baseline of the simulated centre frequency change.
}
\label{Fig2}
\end{centering}
\end{figure*}

\begin{figure*}[t!]
\begin{centering}
\includegraphics[width=0.95\linewidth]{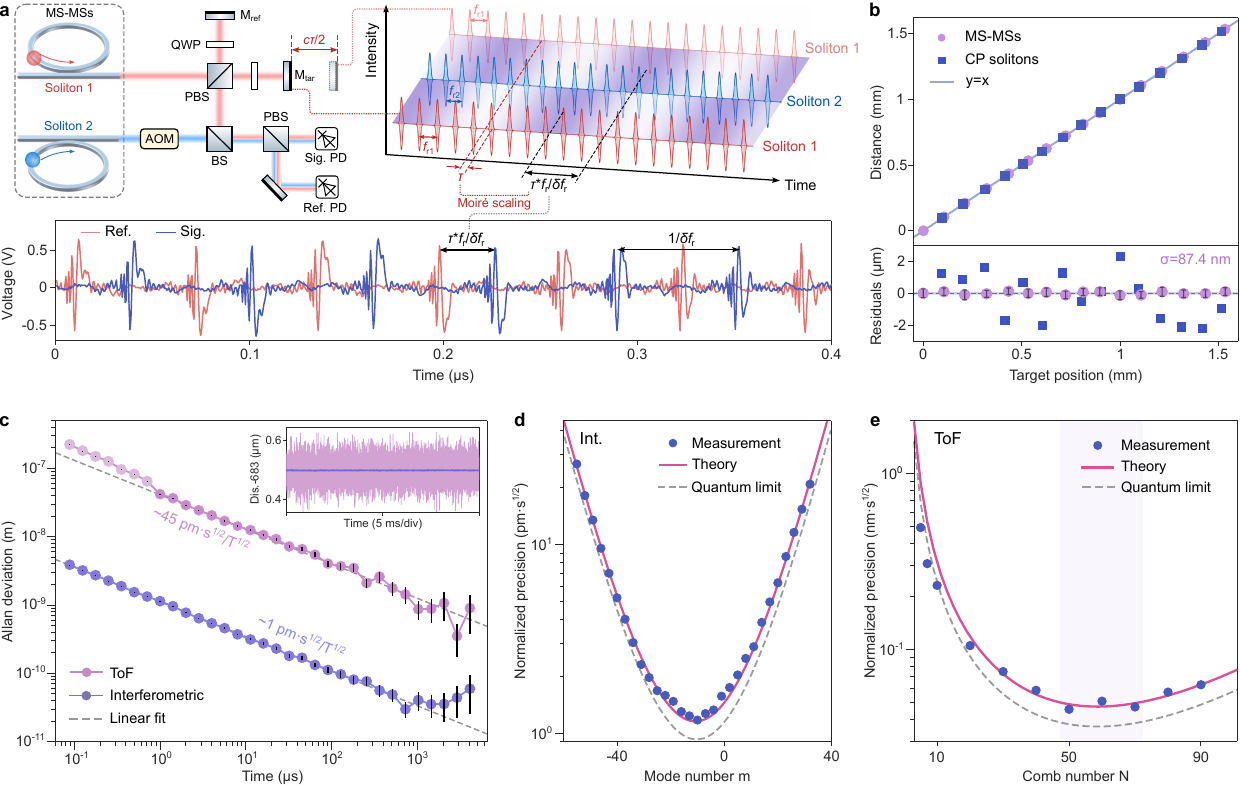}
\captionsetup{singlelinecheck=off, justification = RaggedRight}
\caption{\textbf{Quantum-limited DCR using MS-MSs}.  \textbf{a,} Experimental setup for DCR using polarization multiplexing and an illustration of the $f_r$/$\delta f_r$ Moir\'e scaling factor in DCR. The bottom panel shows the interferograms measured in the signal and reference arms. 
 \textbf{b,} Measured distance when moving the target across the measurement range with the bottom panel showing the residual errors from the ground-truth. CP solitons with forced motion shows greater residual errors \cite{Bao_NC2025nanometric}. 
 \textbf{c,} Measurement precision evaluated by Allan deviation using the time-of-flight (ToF) and interferometric phase methods. The inset shows the measured distance change.  
 \textbf{d,} Measurement precision and the corresponding quantum limit for the interferometric phase method. 
 \textbf{e,} Measured precision for the ToF method when selecting different numbers of comb lines for measurement. The solid and dashed curves show the theoretical precision and the corresponding quantum limit. 
} 
\label{Fig3}
\end{centering}
\end{figure*}

\begin{figure*}[t!]
\begin{centering}
\includegraphics[width=0.95\linewidth]{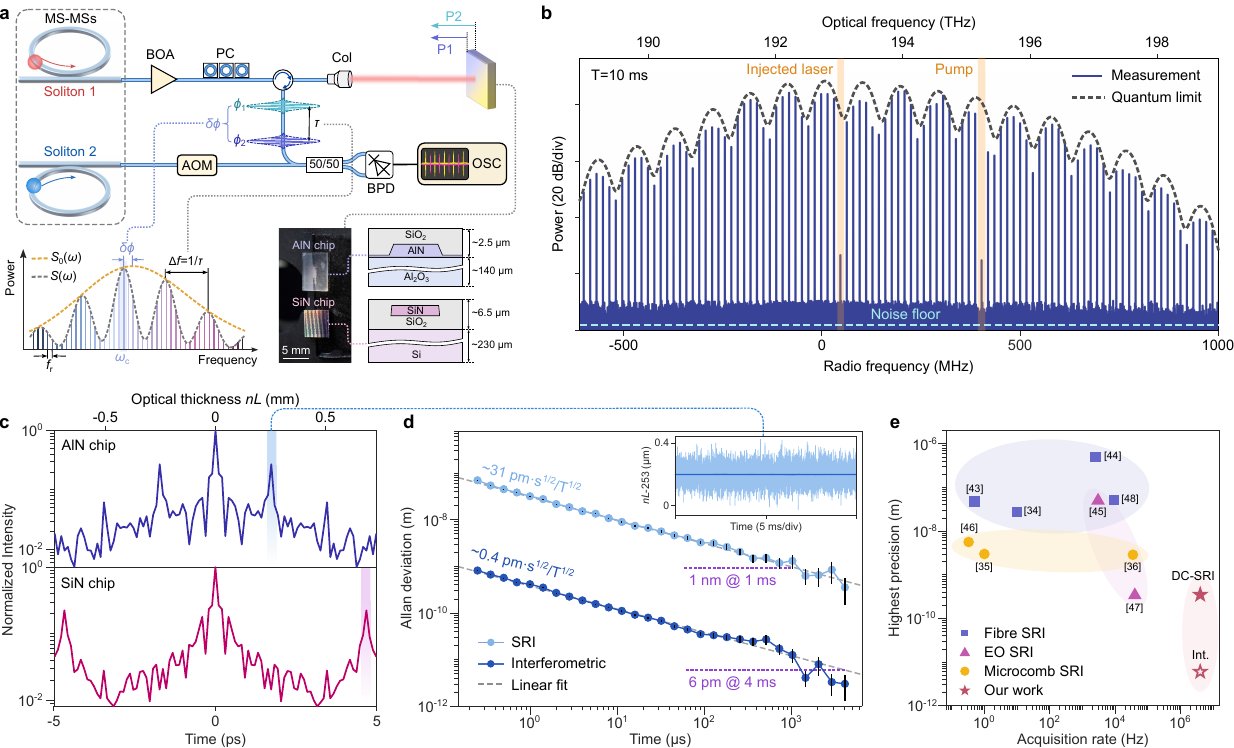}
\captionsetup{singlelinecheck=off, justification = RaggedRight}
\caption{\textbf{Photonic chip thickness measurement using MS-MSs.} \textbf{a,} Illustration of the DC-SRI scheme to measure the thickness of photonic chips, an AlN-on-sapphire chip and a Si$_3$N$_4$-on-Si chip. BOA, booster optical amplifier.   
\textbf{b,} DC-SRI measured modulated spectrum from two reflecting surfaces in 10 ms. The dashed curve shows the theoretical shot-noise limit (Methods).   
\textbf{c,} Fourier transform of the modulated spectral envelope showing the optical thickness of the chips.
\textbf{d,} Allan deviation of the measured thickness using the time-of-flight and interferometric phase methods in DC-SRI. The inset shows the measured absolute thickness.
\textbf{e,} Measurement performance comparison with other SRI-based ranging techniques on measurement rate and the highest precision.
}
\label{Fig4}
\end{centering}
\end{figure*}

In this work, we resolve the above challenges by demonstrating Moir\'e synchronization via single-tone coupling (Fig. \ref{Fig1}a). 
Two microresonators were co-pumped with a frequency offset ($\delta \nu_{\rm P}$) and the two generated solitons attained a stabilized repetition rate offset $\delta f_r$=$\delta \nu_{\rm P}$/$n$ ($n$ is an integer) via single-tone coupling or Kerr-induced synchronization (KIS)  \cite{Srinivasan_Nature2023kerr,Yi_NP2025microcavity}. Thus, multi-heterodyne beat between these two soliton streams whose periods are 1/$f_r$ or 1/($f_r+\delta f_r$) produces interferograms at a significantly enlarged period of 1/$\delta f_r$ with ultra-high stability. The extended timescale represents a temporal analogue to spatial Moir\'e fringes, and we term this soliton synchronization as Moir\'e synchronization. While Moir\'e speedup has been leveraged for dispersion-engineering in coupled-microresonators \cite{Vahala_Science2024multimodality}, we introduce Moir\'e synchronization to elevate mutual coherence between solitons while avoiding forced motions inherent to multi-tone-coupled solitons, such as CP solitons \cite{Vahala_NP2017Counter,Bao_PRX2025rhythmic}. In the buildup of Moir\'e synchronization, we observed soliton tunneling between trapping wells instead of being directly trapped. 


The generated Moir\'e-synchronized microcavity solitons (MS-MSs) enabled us to realize quantum-limited multi-heterodyne measurements using microcombs. In particular, we used them for quantum-limited dual-comb ranging (DCR) \cite{Newbury_NP2009rapid} with a normalized precision of 1 pm$\cdot\sqrt{\rm s}$ and validated an analytical theory on ranging precision using soliton microcombs. Besides DCR, spectrally resolved interferometry (SRI) is another important high-precision ranging technique, but needs bulky spectrometer for measurement \cite{berg2012many,jang2021nanometric,wang2020long}. We exploited MS-MSs to replace bulky spectrometers to demonstrate quantum-limited dual-comb SRI (DC-SRI) for high-precision photonic chip thickness measurement, which boosted the measurement speed by about 100-fold and achieved a record absolute ranging precision of 6 pm at 4 ms (normalized precision of  0.4 pm$\cdot \sqrt{\rm s}$), to our knowledge. 
Our work establishes Moir\'e synchronization for solitons and paves a route towards dual-comb sensors on PICs with quantum-limited precision. 

\noindent \textbf{Demonstration of Moir\'e synchronization.} Dissipative Kerr solitons are generated by coherently pumping microcavities \cite{Kippenberg_NP2014,Kippenberg_Science2018Review}. Hence, one degree of the comb freedoms is naturally anchored by the coherent pump. To derive offset repetition rates, we detuned the two pumps by $\delta \nu_{\rm P}$=352 MHz by shifting one of the split pump using an acousto-optical modulator (AOM), see Fig. \ref{Fig1}a and Supplementary Fig. S1. We thermally aligned the pumped resonances of the two co-pumped high-Q Si$_3$N$_4$ microresonators to ensure simultaneous soliton generation in both microresonators. The fast swept pump method was adopted to mitigate transient thermal instability in soliton generation \cite{Papp_PRL2018,Bao_PRX2025rhythmic}. Optical spectra of the generated solitons are shown in Fig. \ref{Fig1}b. 

Then, we added single-tone coupling to the dual-soliton to establish Moir\'e synchronization (Fig. \ref{Fig1}a). In specific, we filtered out the $n$th line of microcomb-1 (denoted as $\nu_1(n)$, $n$=$-$22) to inject into the other microresonator to phase-lock $\nu_2(n)$ of microcomb-2, which is also known as KIS \cite{Srinivasan_Nature2023kerr,Yi_NP2025microcavity}. Together with the coherent pump, the single-tone coupling suffices to anchor both degrees of microcombs for synchronization. Distinct from CP solitons, where soliton interactions occur via Rayleigh scattering within a single microresonator and inevitably involves multi-tone coupling \cite{Vahala_NP2017Counter,Bao_PRX2025rhythmic}, our dual-microresonator strategy avoids such multi-tone coupling. 

To examine the mutual coherence, we beat the MS-MSs on a balanced photodetector (BPD). Due to the extended timescale, the multi-heterodyne spectrum exhibits an RF comb line spacing of $\delta f_r$=16 MHz reduced from an optical line spacing of $f_r$$\sim$100 GHz. The envelope of the RF comb inherited a sech$^4$-shape from the sech$^2$-shaped optical spectra of the MS-MSs (Fig. \ref{Fig1}c). The RF comb lines can reach a signal-to-noise ratio (RF line power versus average noise floor, denoted as rSNR) as high as 81.5 dB in a measurement time of $T$=10 ms. More than 100 lines with rSNR$>$40 dB can be resolved in 10 ms, limited by the bandwidth of the digitizer (800 MHz). We further evaluated the peak rSNR under different measurement time $T$, and observed a linear scaling of rSNR with $T$, which confirms the excellent mutual coherence of the MS-MSs \cite{Bao_PRX2025rhythmic,Vahala_NC2021architecture}. The inset shows zoom in of the RF tone with the highest rSNR. To validate the MS-MSs are free from residual temporal motion, we beat a microcomb line with a continuous wave (CW) laser \cite{Bao_PRX2025rhythmic}. The beat signal shows a single peak without any additional sidebands; in contrast, similar measurement for CP solitons shows sidebands rooted in multi-tone coupling and soliton motion (Fig. \ref{Fig1}e) \cite{Bao_PRX2025rhythmic}. 

To investigate the quantum limit in dual-microcomb measurements, we measured the variation of rSNR under different received microcomb powers (Fig. \ref{Fig1}f). We kept the powers of the two microcombs balanced and changed their powers simultaneously. The rSNR was observed to transition from a quadratic scaling to a linear scaling with increasing powers. With relatively low received powers, the noise floor was dominated by the detector and the rSNR scaled quadratically. When total power received by the BPD exceeded 8 $\mu$W, a linear scaling was observed, which is a signature of quantum-limited multi-heterodyne measurements (Methods). The rSNR can be ultimately limited by the dynamic range of the detector \cite{Newbury_OE2010sensitivity}. Note that the quantum limit here is based on the shot-noise limited rSNR in the frequency domain (similar to ref. \cite{Diddams_Science2025squeezed}), whereas quantum limit in ref. \cite{Newbury_Nature2022time} refers to shot-noise limited SNR in the time domain.

\noindent \textbf{Buildup dynamics of Moir\'e synchronization.} 
The soliton microcomb acts as an array of coupled oscillators to establish Moir\'e synchronization in the presence of single-tone injection. More specifically, our measurement and analysis shows that the soliton adapts its centre frequency (thus, its $f_r$ via dispersion) to achieve Moir\'e synchronization (Fig. \ref{Fig2}a). During the buildup, we observed the soliton can tunnel between trapping wells.

To measure the buildup dynamics, we leveraged the relatively large $\delta f_r$=16 MHz between the interacting solitons to capture the transient temporal and spectral dynamics using their interferograms. Similar dual-comb interferograms between a microcomb and an electro-optical comb have been used to image soliton generation dynamics \cite{Vahala_NC2018solitondynamics}. Here, we used an intensity modulator to control the power of $\nu_1(n)$ injected into the other microcavity and measured the transient dynamics using the two interacting microcombs themselves. We also monitored the beat signal between $\nu_1(n)$ and $\nu_2(n)$ in Fig. \ref{Fig2}b (top panel). When the injected power reached a certain threshold, phase-locking between $\nu_1(n)$ and $\nu_2(n)$ was realized and the beat signal changed smoothly. Below the threshold, the beat signal can have abrupt jumps (inset of the top panel). Such a change is associated with the well-known 2$\pi$ phase-slip during the buildup of injection locking \cite{Mooij2006SuperconductingNA}. The bottom panel of Fig. \ref{Fig2}b shows the measured dual-soliton interferograms. When zooming in the interferograms (inset of the bottom panel), RF pulses with a spacing of 1/$\delta f_r$ can be observed. RF pulses measured within the phase-slip regime appear to be different from other RF pulses. 

To reconstruct the soliton dynamics, we segmented the measured interferograms by 1/$\delta f_r$ and plotted the pulses in a co-rotating frame (Fig. \ref{Fig2}c) \cite{Vahala_NC2018solitondynamics}. 
When the phase-slip occurred, we observed the soliton position jumped by 1/$nf_r$. Equivalently, soliton tunneled between trapping well mediated by the single-tone $\nu_1(n)$ injection. Such a tunneling arose from the abrupt spectral centre frequency shift during the phase-slip between $\nu_1(n)$ and $\nu_2(n)$, which can induce abrupt changes in spectral recoil \cite{Bao_eLight2026photonic}. The simulated spectral dynamics can be found in Fig. \ref{Fig2}d, which shows an abrupt red-shift of about 0.4 THz for the spectral centre frequency, see red curve in Fig. \ref{Fig2}d and details of simulations based on the Lugiato-Lefever equation \cite{Kippenberg_Science2018Review} in Supplementary Sec. 2. For a microresonator with anomalous group velocity dispersion, such a red-shift means slow down of the soliton by the single-tone coupling. Hence, the soliton appeared at moments with larger fast time in Fig. \ref{Fig2}c. Then, we analyzed the measured spectral centre frequencies of the soliton by Fourier transforming RF pulses measured within a single period. Solitons within and outside the phase-slip regime had centre frequencies differed by about 0.4 THz (Fig. \ref{Fig2}e). We further plot the measured centre frequencies as the blue curve in Fig. \ref{Fig2}d, which is consistent with the simulation. Similar to the buildup dynamics, measurement and simulation show similar soliton tunneling and centre frequency shift when decreasing the injected power to de-synchronize the solitons (Figs. \ref{Fig2}b, c). Hysteresis can be observed during the de-synchronization; for instance, the step length between soliton tunneling is different from the synchronization buildup under a same injected power. 

In addition to the abrupt spectral shift responsible for soliton tunneling, simulations show that the centre frequency of microcomb-2 needs to shift towards a higher (lower) frequency to establish (deactivate) Moir\'e synchronization in our case. We retrieved an overall centre frequency shift of about 40 GHz for microcomb-2 using RF pulses measured outside the tunneling regime, which agrees with the baseline of the simulated centre frequency shift during the buildup and unlocking (Fig. \ref{Fig2}f).


\noindent \textbf{Quantum-limited DCR.} Spatial Moir\'e fringes (e.g., optical linear encoder) enable precise displacement measurement. MS-MSs can be used similarly for precise absolute ranging. When there is a temporal delay caused by the target $\tau$, interferograms of MS-MSs experience the $f_r/\delta f_r$ Moir\'e scaling factor and shift by $f_r \tau/\delta f_r$ (Fig. \ref{Fig3}a). This is also known as the DCR technique \cite{Newbury_NP2009rapid,Bao_NC2025nanometric,Wu_Engineering2018}. Here, MS-MSs enabled quantum-limited DCR using microcombs. We built a DCR setup shown in Fig. \ref{Fig3}a, where polarization multiplexing was used to cancel random fluctuations of optical fibres \cite{Kim_MST2013absolute,Bao_eLight2026photonic}. The bottom panel of Fig. \ref{Fig3}a shows the measured interferograms for the signal and reference arms, exhibiting a delay of $f_r \tau/\delta f_r$ between them. 

We first derived the measured distance using the time-of-flight (ToF) method \cite{Newbury_NP2009rapid,Bao_NC2025nanometric,Bao_eLight2026photonic} (Methods). When moving the target mirror across the measurement range (about 1.5 mm), the measured distance is in excellent agreement with the ground truth of the mirror movement calibrated by a laser interferometer (Fig. \ref{Fig3}b). The residual errors between them has a standard deviation as low as 87 nm, suggesting the MS-MSs are free from residual soliton motion. Conversely, the distance measured by CP solitons has a systematic deviation from the ground truth, which arose from the soliton motion due to the rhythmic interactions between CP solitons (squares in Fig. \ref{Fig3}b) \cite{Bao_NC2025nanometric,Bao_PRX2025rhythmic}. 

The fastest measurement speed is $\delta f_r$=16 MHz, about an order of magnitude higher than CP solitons \cite{Bao_NC2025nanometric}. Then, we evaluated the ranging precision of the ToF measured distance by Allan deviation, which scales as 45 pm$\cdot\sqrt{\rm s}$/$\sqrt{T}$ (Fig. \ref{Fig3}c). For measurement time $T<$1 $\mu$s, we used less comb lines for distance derivation to avoid spectral aliasing between positive and negative frequencies, as the corresponding low RF frequency resolution cannot resolve this spectral aliasing. Hence, the normalized precision is slightly lower. For the shortest measurement time $T$=62.5 ns, the measurement precision is 224.1 nm, which is smaller than $\lambda$/4 ($\lambda$ is a wavelength) and satisfies the requirement to resolve the ambiguity in interferometric measurement using a single comb line \cite{Newbury_NP2009rapid,Bao_eLight2026photonic}. For interferometric measurement, our system had a precision scaling as 1 pm$\cdot\sqrt{\rm s}$/$\sqrt{T}$ and the highest precision reached was 35 pm at 1 ms.

This normalized precision is slightly higher than our recently demonstrated optically timing-engineered microcomb (OTEM) ranging system \cite{Bao_eLight2026photonic}, which may be attributed to the quantum-limited rSNR here. For the interferometric ranging approach, the precision is simply proportional to 1/$\sqrt{\rm rSNR(\textit{m})}$ ($m$ is a comb mode index) \cite{Bao_NC2025nanometric,Bao_eLight2026photonic}. Therefore, the ranging precision using different comb modes changes in a sech$^{-2}$ manner, and is close to the quantum limit (see Fig. \ref{Fig3}e and Methods). For ToF-DCR, the precision is determined in a more complicated way and selecting more comb lines around the pump does not always lead to a higher precision (Fig. \ref{Fig3}e). With sech$^4$-shaped rSNR($m$), we derived an analytical theory for the ToF precision using sech-solitons, in excellent agreement with our measurement (Methods). Again, our measured ToF precision is close to the quantum limit. For solitons with a power spectrum of sech$^2$($m/m_0$) where $m_0$ stands for bandwidth, measurement and analysis reveal that selecting $\sim$2$m_0$ comb lines around the spectral centre (about 60 lines in our case) yields the highest ToF-DCR precision (Methods). This constitutes a universal optimization rule for DCR systems using combs with sech$^2$-like spectra.

\noindent \textbf{Photonic chip thickness measurement using DC-SRI.} The mutually coherent MS-MSs further enabled high-precision measurement of thickness between optical surfaces (Fig. \ref{Fig4}a). The two reflected pulses with a delay of $\tau$ interfere in the spectral domain, producing spectral fringes with a period of 1/$\tau$. The modulated spectrum can be measured to derive the thickness. This approach has the same root with the SRI technique \cite{berg2012many,jang2021nanometric,wang2020long}. To date, SRI has relied upon bulky spectrometers to measure the modulated spectrum. Here, the spectrum was measured by the other soliton via multi-heterodyne measurements, enabling much faster acquisition.

In the experiment, we used the MS-MSs to measure the thickness of two photonic chips (AlN-on-sapphire and Si$_3$N$_4$-on-Si platforms) by DC-SRI. An example of the modulated spectrum measured in 10 ms is shown in Fig. \ref{Fig4}b, which also exhibits shot-noise limited rSNR for the RF comb lines (Methods). 
Fourier transform of the spectral envelope yields the thickness (more specifically optical path length, see Fig. \ref{Fig4}c). Limited by the available microcomb bandwidth, we mainly measured the optical thickness of the relatively thick sapphire or silicon substrate. For the $\sim$1 $\mu$m AlN or SiN layer, the spectral fringes should have a period of about 75 THz. Hence, ultra-broadband (e.g., octave spanning) microcombs or supercontinuum are needed to measure it by DC-SRI. 

The measured thickness of the sapphire substrate in 10 ms with an update rate of 4 MHz is shown in the inset of Fig. \ref{Fig4}d. The measurement precision evaluated by Allan deviation reached a normalized precision as high as 31 pm$\cdot \sqrt{\rm s}$ (Fig. \ref{Fig4}d). Moreover, since the two reflected pulses also have a phase delay, the measured phase of an individual comb line can also be leveraged to derive the optical thickness after resolving the $\lambda$/2 non-ambiguity range by the above ToF approach \cite{jang2021nanometric} (see Methods and inset of Fig. \ref{Fig4}d). This interferometric phase further elevated the normalized precision to 0.4 pm$\cdot \sqrt{\rm s}$, and the highest precision converged to 6 pm at 4 ms. Because the thickness of the photonic chips is more stable than the free-space path length in Fig. \ref{Fig3}a, the Allan deviation kept converging in this measurement, while it started to increase after reaching 35 pm at 1 ms in Fig. \ref{Fig3}c. Comparing with other SRI-based absolute ranging techniques \cite{maeng2012uncertainty, leundk2017high, berg2012many, jang2022comb, wang2025cross,jang2021nanometric,jang2025approaching,wang2020long,niu2022arbitrary}, our DC-SRI improved the measurement speed by 100-fold and the highest precision by 57-fold (Fig. \ref{Fig4}e, see comprehensive comparison in Supplementary Sec. 6). 


\noindent \textbf{Discussions.} We have realized quantum-limited multi-heterodyne measurements using MS-MS microcombs. Single-tone coupling endows rigid mutual coherence between solitons without inducing complex interactions. These features enabled us to reach quantum-limited DCR with a normalized precision of 1 pm$\cdot \sqrt{\rm s}$. We further exploited MS-MSs to demonstrate DC-SRI, which rapidly measured thickness between optical surfaces without moving parts and reached a  precision of 6 pm at 4 ms. Such an unprecedented measurement capability using chip-based systems can be useful for atomic-level manufacturing \cite{wang2026strategy} and optical metrology of semiconductor devices \cite{Vladar_NE2018metrology}. For example, the ability to measure thickness change precisely and rapidly may support in-situ endpoint detection in wafer thinning for 3D chip integration or deep etching of silicon-on-insulator micro-electro-mechanical systems devices, where small changes in the remaining thickness of tens-of-micron silicon layer must be tracked during material removal \cite{wang2026strategy}. However, mechanical scan needed in white-light interferometers hinders such tracking. 
Our measurement validated analytical theory also lays the foundation for optimizing PIC-based multi-heterodyne system approaching the quantum-limited regime. The MS-MSs can pair with interleaved difference-frequency generation (iDFG) to implement high-resolution mid-infrared dual-comb spectroscopy in chip-based platforms \cite{Vahala_NC2021architecture,Vahala_Optica2020interleaved}.  
Beyond ranging and spectroscopy, the MS-MSs can be used for microwave photonics \cite{Papp_NP2026wide}, clock networking \cite{Newbury_NP2013optical} as well as imaging and holography \cite{Picque_NP2021dual,Vahala_Optica2019microresonator} (Fig. \ref{Fig1}a). For soliton physics, our work introduces Moir\'e synchronization and reveals tunneling dynamics for Kerr solitons in trapping wells, which may deserve further investigation for solitons reinforced by quadratic nonlinearities \cite{Marandi_Nature2026topological}. Finally, the quantum limit may be overcome by using squeezed or entangled MS-MSs  \cite{Diddams_Science2025squeezed,Zhang_PRX2025entangled}. 

\vspace{3 mm}

\noindent{\bf Methods}

{\small
\noindent \textbf{Experimental setup for Moir\'e synchronization.} A pump laser was split into two arms by an AOM, with one arm frequency-shifted by \(\delta\nu_{\mathrm{P}}=352~\mathrm{MHz}\), to co-pump two \(\mathrm{Si}_{3}\mathrm{N}_{4}\) microresonators with an on-chip pump power about 200 mW in each arms. The foundry fabricated microresonators \cite{Liu_PR2023foundry} have intrinsic and coupling \(Q\)-factors of about \(10.2\times10^{6}\) and \(7.1\times10^{6}\), respectively. 
The two chips were temperature controlled by two thermoelectrical coolers (TECs) so that the pumped modes were aligned around \(1536.28~\mathrm{nm}\). The free spectral range of the two microresonators differs by about 10 MHz, and spectral centre frequency difference between them can further contribute to $\delta f_r$. In the experiment, we filtered the \(n=-22\) comb line and amplified it to on-chip power of $\sim$3 mW to inject into the other microresonator. 
A second AOM was inserted to shift the frequency of one of the generated solitons by 55 MHz to avoid spectral aliasing \cite{Vahala_NC2021architecture}. More experimental details can be found in Supplementary Sec. 1.

\vspace{1 mm}

\noindent \textbf{Quantum limit of rSNR.} The standard quantum limit (or shot-noise limit) of rSNR in dual-microcomb measurements can be derived as \cite{villares2014dual,Diddams_Science2025squeezed},
\begin{equation}
\text{rSNR}_{\text{sql}}(m, T) = \frac{\eta T}{h \nu} \frac{P_{\text{line},1}(m) P_{\text{line},2}(m)}{P_{\text{tot},1} + P_{\text{tot},2}},
\label{EqnSQL}
\end{equation}
where $h\nu$ is the photon energy, $1/T$ sets the measurement bandwidth, $\eta$ is quantum efficiency of the detector ($\eta$=0.7), $P_{\text{line},1(2)}(m)$ is the power of the $m$th comb line with respect to the pump for microcomb-1(2) and $P_{\rm tot, 1(2)} =\sum P_{\text{line},1(2)}(m)$ is the total power of microcomb-1(2). For balanced detection, these are powers received by the BPD, rather than power on an individual detector within the BPD. When keeping $P_{\rm tot, 1}$ and $P_{\rm tot, 2}$ balanced and varying them simultaneously, rSNR$_{\rm sql}$ changes linearly with the received comb power (Fig. \ref{Fig1}f).

For Fig. \ref{Fig4}b, considering the RF comb line near the spectral centre with the highest SNR, where $P_{\text{line},1}(-11) = 4.7\ \mu\text{W}$, $P_{\text{line},2}(-11) = 0.25 ~ \mu\text{W}$, and the total received power $P_{\text{tot},1} + P_{\text{tot},2} = 207\ \mu\text{W}$. 
At $T=10$ ms, the highest measured rSNR was 81 dB, about 4 dB below the theoretical quantum limit of 85 dB. Uncertainty in optical power measurement and misaligned polarization between combs may contribute to the slight discrepancy. Similar-level discrepancy was also reported in other dual-comb systems \cite{Newbury_Nature2022time,villares2014dual,Camenzind_CLEO2024shot}. 
With this rSNR$_{\rm sql}$, the dashed curve representing the shot-noise limit in Fig. \ref{Fig4}b is plotted by fitting the RF spectrum to the following Eq. \ref{EqSRI}.

\vspace{1 mm}

\noindent \textbf{Absolute distance retrieval for DCR and DC-SRI.} For DCR, the absolute distance was derived in the same way with previous work \cite{Newbury_NP2009rapid,Bao_NC2025nanometric,Bao_eLight2026photonic}. We first retrieved the phase spectra in multi-heterodyne measurements, which has a relationship with the distance $L$ as,  
\begin{equation}
\phi_{\mathrm{sig}}(m)-\phi_{\mathrm{ref}}(m)=\frac{2\omega L}{c}+\frac{4\pi L}{\lambda(m)},
\label{EqDCR}
\end{equation}
where $\phi_{\rm sig (ref)}(m)$ is the measured phase spectrum in the signal (reference) arm and $c$ is the light speed in the air. By linearly fitting the phase spectrum, we can derive the distance via the so-called ToF approach \cite{Newbury_NP2009rapid}. We can further derive the distance using the phase of an individual $m$th line as $L_{\rm int}=M\lambda(m)/2+\lambda(m)[\phi_{\mathrm{sig}}(m)-\phi_{\mathrm{ref}}(m)]/4\pi$, where $\lambda(m)$ is the wavelength for the $m$th micrOcomb line and $M$ is an integer, which was determined to be 12495 using the ToF measured distance when it converges to a precision finer than $\lambda(m)$/4 \cite{Newbury_NP2009rapid}. For Fig. \ref{Fig3}c, we used $m$=$-$10 ($\lambda(m)$=1544.22 nm).


For DC-SRI, the modulated spectrum envelope $S(\omega)$ of the two reflected pulses is determined as, 

\begin{equation}
S(\omega)=S_0(\omega)\left[1+r\cos(\omega\tau+\phi_{\rm sri,0})\right], 
\label{EqSRI}
\end{equation}
where $S_0(\omega)$ denotes the un-modulated spectral envelope, modeled by mulitiplying the sech$^4$ spectrum by a third-order polynomial correction to account for the spectral response of the amplifier in Fig. \ref{Fig4}a, $r$ is the ratio between two pulse amplitude, $\tau$ is the temporal delay between the two reflected pulses and $\phi_{\rm sri,0}$ corresponds to the phase delay between their carrier; $\omega$ is a frequency relative to the carrier frequency, which is can be a comb line frequency (unnecessarily being the pump). To derive the delay $\tau$, we Fourier transform the spectral envelope $S(\omega)$. This Fourier transform yields a peak in the time time domain, whose position corresponds to $\tau$. Instead of determining the $\tau$ directly in the time domain, we filtered the temporal peak and inverse-Fourier-transformed it back to the frequency domain and derived the corresponding phase spectrum $\phi_{\rm sri}(\omega)$. Then, $\tau$ was derived by linearly fitting $\phi_{\rm sri}(\omega)$, see more details in Supplementary Fig. S3.  

$\phi_{\rm sri,0}\equiv\phi_{\rm sri}(0)$ was used for the interferometric phase approach in DCR-SRI, where we chose the $m=-$13th microcomb line as the carrier in Eq. \ref{EqSRI}. Distance was derived as $L_{\rm int}=M\lambda(m)/2+\lambda(m)\phi_{\rm sri,0}/4\pi$, where $M$ was derived in the ToF step.  In Fig. \ref{Fig4}d, we used $\lambda(m)$=1546.62 nm and determined $M$=322. Note that $L_{\rm int}$=$n_pL$ while ToF determined length $L_{\rm tof}$=$n_gL$, where $n_{p(g)}$ is the phase (group) refractive index and $L$ is the physical thickness. For sapphire, $n_{p}$ and $n_{g}$ differ by 0.027 around 1550 nm. 

\vspace{1 mm}

\noindent \textbf{Theory of interferometric-DCR precision.}
Since the phase fluctuation of the $m$th measured RF comb line is determined as $\sigma_\phi$=rSNR$^{-1/2}(m, T)$, DCR precision using the interferometric phase can be written as \cite{Bao_NC2025nanometric,Bao_eLight2026photonic},

\begin{equation}
\sigma_{\rm L}(m, T)=\frac{\sqrt{(1+\alpha)}\sigma_{\phi}(m, T)\lambda(m)}{4\pi}=\frac{\sqrt{(1+\alpha)}\lambda(m)}{4\pi\sqrt{\text{rSNR}(m,T)}}, 
\label{eqnIntPrecision}
\end{equation}
where $\alpha$ is rSNR ratio between the signal and reference arms ($\alpha$=0.9), and $\lambda(m)$ is the wavelength for the $m$th microcomb line. Considering the sech$^4$-shape of the RF spectrum, the variation of rSNR across the spectrum can be written as

\begin{equation}
{\rm rSNR}(m,T)=K(T) {\rm sech}^4\left(\frac{m}{m_0}\right), 
\label{eqnSech4}
\end{equation}
where $K(T)$ is the highest rSNR of the sech$^4$-spectrum and $m_0\delta f_r$ stands for a bandwidth of the RF comb ($m_0$ fitted to be 31.5).  
For the theoretical precision in Fig. \ref{Fig3}d (solid curve), we fitted the measurement precision using Eqs. \ref{eqnIntPrecision}, \ref{eqnSech4}.

By replacing rSNR($m, T$) in Eq. \ref{eqnIntPrecision} by rSNR$_{\rm sql}$($m, T$), we can have the quantum-limited DCR precision using interferometric phase. In this case, we estimated quantum-limited $K_{\rm sql}(T)$ as follows. For the two microcomb lines generating the highest rSNR, we had $P_{\text{line},1}(-10)\approx$ 0.4 $\mu$W and  $P_{\text{line},2}(-10)\approx$ 0.5 $\mu$W and the received power was $P_{\text{tot},1} + P_{\text{tot},2}=$ 43 $\mu$W. These powers yield $K$=83.7 dB at $T$=10 ms. With $m_0$=31.5, we plotted the dashed curve in Fig. \ref{Fig3}d as the quantum-limited DCR precision using interferometric phase.



\vspace{1mm}
\noindent \textbf{Theory of ToF-DCR precision.} In our previous work, we derived the ranging precision of ToF-DCR as \cite{Bao_NC2025nanometric}, 
\begin{equation}
\sigma_{\rm L}(T)=\frac{\sqrt{3} \sqrt{1+\alpha} c}{2 \pi f_r N\sqrt{N} \sqrt{\mathrm{rSNR}_{\mathrm{eff}}(T)}},
\label{EqToFPrecision1}
\end{equation}
where $N$ is the number of comb lines used to for fit in ToF-DCR, and we defined an effective rSNR$_{\rm eff}(T)$ to account for the variation of rSNR($m, T$) across the spectrum. For CP solitons impacted by the rhythmic interactions, soliton motion-induced sidebands cause rSNR($m, T$) to deviate from a sech$^4$ spectrum and we need to derive rSNR$_{\rm eff}(T)$ numerically \cite{Bao_NC2025nanometric}. For MS-MSs, rSNR($m, T$) follows a well-defined sech$^4$ distribution (Eq. \ref{eqnSech4}), which enables us to derive rSNR$_{\rm eff}(T)$ analytically.

Without loss of generality, we chose an odd $N$ and the used comb line index $m \in [-(N-1)/2, ~(N-1)/2]$ for ToF-DCR. 
$\phi_{\rm sig}(m)$ has fluctuations with a variance of $\sigma_\phi^2(m) = \cosh^4(m/m_0)/K$ 
(influence of phase fluctuations of $\phi_{\rm sig}(m)$ is included in the factor $\alpha$ in Eq. \ref{EqToFPrecision1}). A linear fit of the phase spectrum $\phi_{\rm sig}(m)$ to $\beta m + \varepsilon$ can induce fluctuations of slope $\beta$, resulting in distance variations. 
According to the law of error propagation \cite{Bevington1969}, the variance of $\beta$ is,
\begin{equation}
\sigma^2_\beta = \frac{\sum m^2 \sigma_\phi^2(m)}{(\sum m^2)^2}.
\label{EqSlope}
\end{equation}

As defined in ref. \cite{Bao_NC2025nanometric}, we introduce an \(\mathrm{rSNR}_{\mathrm{eff}}\) so as to have a homoscedastic case where all the RF comb tones have an identical equivalent phase variance \(\sigma_{\phi,\mathrm{eff}}^2 = \mathrm{rSNR}_{\mathrm{eff}}^{-1}\). In this case, the fitted slope should have a variance of \(1/(\mathrm{rSNR}_{\mathrm{eff}} \sum m^2)\). By equating the actual slope variance in Eq. \ref{EqSlope} to the equivalent variance \(1/(\mathrm{rSNR}_{\mathrm{eff}} \sum m^2)\), we derived an analytical expression for \(\mathrm{rSNR}_{\mathrm{eff}}\) as,
\begin{equation}
\mathrm{rSNR}_{\mathrm{eff}}(T)
=
\frac{K(T)\sum m^2}
{\sum m^2 \cosh^4(m/m_0)}\approx
\frac{32Ne^{-\frac{2N}{m_0}}}{3m_0}
K(T),
\label{EqrSNReff}
\end{equation}
where the approximation holds for sufficiently large $N$ and $m_0$. Substituting Eq. \ref{EqrSNReff} into Eq. \ref{EqToFPrecision1}, the ToF-DCR precision was simplified as, 
\begin{equation}
\sigma_{\rm L}(T)\approx
\frac{c\sqrt{3(1+\alpha)}}{2\pi f_r N^{2}}
\sqrt{\frac{3m_0}{32K(T)}}\,
e^{\frac{N}{m_0}},
\label{EqToFPrecisionSimplified}
\end{equation}
which is minimized around
$N_{\mathrm{opt}}\approx 2m_0$ when using sech-soliton for DCR. For the measurement in Fig. \ref{Fig3}, $N_{\rm opt}$ $\approx$ 63. Therefore, the highest ToF-DCR precision in the quantum-limited regime can be written as, 
\begin{equation}
\sigma_{\rm L,\min}(T)\approx
\frac{3e^2c\sqrt{1+\alpha}}
{32\sqrt{2}\,\pi f_r\,m_0^{3/2}\sqrt{K_{\rm sql}(T)}}.
\label{EqMinToFPrecision}
\end{equation}








\vspace{3 mm}
\noindent \textbf{Data Availability.}
The data that support the plots within this paper and other findings are available in the paper.

\noindent \textbf{Acknowledgements.}
We thank Prof. Qiang Liu and Prof. Yidong Tan at Tsinghua University for discussions and equipment loan. The silicon nitride chip used in this work was fabricated by Qaleido Photonics. This work is supported by the National Key R\&D Program of China (2023YFB3211200), by the National Natural Science Foundation of China (62375150, 62250071, 62175127), by the Tsinghua-Toyota Joint Research Fund. J.L. acknowledges support from National Natural Science Foundation of China (U25D9005), Quantum Science and Technology–National Science and Technology Major Project (2023ZD0301500), Shenzhen Science and Technology Program (RCJC20231211090042078 and KQTD20251201091722036), and National Key R\&D Program of China (2024YFA1409300).
\vspace{1 mm}

\noindent\textbf{Author Contributions.} Z.W. led the experiments and analysis with assistance from C.L., H.P., and C.Y.; C.L., H.P., Z.W. ran the simulations; Y.H., Z.Z. and J.L. prepared and characterized the Si$_3$N$_4$ chip. The project was supervised by C.B.

\vspace{1 mm}
\noindent \textbf{Competing Interests.} The authors declare no competing interests.

\bibliography{main}

@article{Newbury_Optica2016,
  title={Dual-comb spectroscopy},
  author={Coddington, Ian and Newbury, Nathan and Swann, William},
  journal={Optica},
  volume={3},
  number={4},
  pages={414--426},
  year={2016},
  publisher={Optical Society of America}
}

@article{Vahala_Science2016,
  title={Microresonator soliton dual-comb spectroscopy},
  author={Suh, Myoung-Gyun and Yang, Qi-Fan and Yang, Ki Youl and Yi, Xu and Vahala, Kerry J},
  journal={Science},
  volume={354},
  number={6312},
  pages={600--603},
  year={2016},
  publisher={American Association for the Advancement of Science}
}

@article{Vahala_NP2017Counter,
  title={Counter-propagating solitons in microresonators},
  author={Yang, Qi-Fan and Yi, Xu and Yang, Ki Youl and Vahala, Kerry},
  journal={Nature Photonics},
  volume={11},
  number={9},
  pages={560--564},
  year={2017},
  publisher={Nature Research}
}

@article{Kippenberg_NP2014,
  title={Temporal solitons in optical microresonators},
  author={Herr, Tobias and Brasch, Victor and Jost, John D and Wang, Christine Y and Kondratiev, Nikita M and Gorodetsky, Michael L and Kippenberg, Tobias J},
  journal={Nature Photonics},
  volume={8},
  number={2},
  pages={145},
  year={2014},
  publisher={Nature Publishing Group}
}

@article{Kippenberg_Science2018Range,
  title={Ultrafast optical ranging using microresonator soliton frequency combs},
  author={Trocha, Philipp and Karpov, M and Ganin, D and Pfeiffer, Martin HP and Kordts, Arne and Wolf, S and Krockenberger, J and Marin-Palomo, Pablo and Weimann, Claudius and Randel, Sebastian and others},
  journal={Science},
  volume={359},
  number={6378},
  pages={887--891},
  year={2018},
  publisher={American Association for the Advancement of Science}
}

@article{Kippenberg_Science2018Review,
  title={Dissipative {Kerr} solitons in optical microresonators},
  author={Kippenberg, Tobias J and Gaeta, Alexander L and Lipson, Michal and Gorodetsky, Michael L},
  journal={Science},
  volume={361},
  number={6402},
  pages={eaan8083},
  year={2018},
  publisher={American Association for the Advancement of Science}
}

@article{Papp_PRL2018,
  title={Thermal and nonlinear dissipative-soliton dynamics in {K}err-microresonator frequency combs},
  author={Stone, Jordan R and Briles, Travis C and Drake, Tara E and Spencer, Daryl T and Carlson, David R and Diddams, Scott A and Papp, Scott B},
  journal={Phys. Rev. Lett.},
  volume={121},
  number={6},
  pages={063902},
  year={2018},
  publisher={APS}
}

@article{Vahala_NC2018solitondynamics,
  title={Imaging soliton dynamics in optical microcavities},
  author={Yi, Xu and Yang, Qi-Fan and Yang, Ki Youl and Vahala, Kerry},
  journal={Nature Communications},
  volume={9},
  page={3565},
  year={2018}
}

@article{Akhmediev_NP2012,
  title={Dissipative solitons for mode-locked lasers},
  author={Grelu, Philippe and Akhmediev, Nail},
  journal={Nature Photonics},
  volume={6},
  number={2},
  pages={84},
  year={2012},
  publisher={Nature Publishing Group}
}

@article{Gaeta_NP2018Synchronization,
  title={Synchronization of coupled optical microresonators},
  author={Jang, Jae K and Klenner, Alexander and Ji, Xingchen and Okawachi, Yoshitomo and Lipson, Michal and Gaeta, Alexander L},
  journal={Nature Photonics},
  volume={12},
  number={11},
  pages={688},
  year={2018},
  publisher={Nature Publishing Group}
}

@article{Vahala_NP2021,
  title={Quantum diffusion of microcavity solitons},
  author={Bao, Chengying and Suh, Myoung-Gyun and Shen, Boqiang and {\c{S}}afak, Kemal and Dai, Anan and Wang, Heming and Wu, Lue and Yuan, Zhiquan and Yang, Qi-Fan and Matsko, Andrey B and others},
  journal={Nature Physics},
  volume={17},
  number={4},
  pages={462--466},
  year={2021},
  publisher={Nature Publishing Group}
}

@article{Liu_PR2023foundry,
  title={Foundry manufacturing of tight-confinement, dispersion-engineered, ultralow-loss silicon nitride photonic integrated circuits},
  author={Ye, Zhichao and Jia, Haiyan and Huang, Zhangjun and Shen, Chen and Long, Jinbao and Shi, Baoqi and Luo, Yi-Han and Gao, Lan and Sun, Wei and Guo, Hairun and others},
  journal={Photonics Research},
  volume={11},
  number={4},
  pages={558--568},
  year={2023},
  publisher={Optica Publishing Group}
}

@article{Vahala_NC2021architecture,
  title={Architecture for microcomb-based {GH}z-mid-infrared dual-comb spectroscopy},
  author={Bao, Chengying and Yuan, Zhiquan and Wu, Lue and Suh, Myoung-Gyun and Wang, Heming and Lin, Qiang and Vahala, Kerry J},
  journal={Nature Communications},
  volume={12},
  number={1},
  pages={6573},
  year={2021},
  publisher={Nature Publishing Group UK London}
}

@article{Vahala_Science2019vernier,
  title={Vernier spectrometer using counterpropagating soliton microcombs},
  author={Yang, Qi-Fan and Shen, Boqiang and Wang, Heming and Tran, Minh and Zhang, Zhewei and Yang, Ki Youl and Wu, Lue and Bao, Chengying and Bowers, John and Yariv, Amnon and others},
  journal={Science},
  volume={363},
  number={6430},
  pages={965--968},
  year={2019},
  publisher={American Association for the Advancement of Science}
}

@article{Bao_PRAppl2023vernier,
  title={Vernier Frequency Locking in Counterpropagating {K}err Solitons},
  author={Wang, Yifei and Yang, Changxi and Bao, Chengying},
  journal={Phys. Rev. Appl.},
  volume={20},
  number={1},
  pages={014015},
  year={2023},
  publisher={APS}
}

@article{Diddams_Science2020optical,
  title={Optical frequency combs: Coherently uniting the electromagnetic spectrum},
  author={Diddams, Scott A and Vahala, Kerry and Udem, Thomas},
  journal={Science},
  volume={369},
  number={6501},
  pages={eaay3676},
  year={2020},
  publisher={American Association for the Advancement of Science}
}

@article{Newbury_NP2009rapid,
  title={Rapid and precise absolute distance measurements at long range},
  author={Coddington, Ian and Swann, William C and Nenadovic, Ljerka and Newbury, Nathan R},
  journal={Nature Photonics},
  volume={3},
  number={6},
  pages={351--356},
  year={2009},
  publisher={Nature Publishing Group UK London}
}

@article{Newbury_Nature2023quantum,
  title={Quantum-limited optical time transfer for future geosynchronous links},
  author={Caldwell, Emily D and Deschenes, Jean-Daniel and Ellis, Jennifer and Swann, William C and Stuhl, Benjamin K and Bergeron, Hugo and Newbury, Nathan R and Sinclair, Laura C},
  journal={Nature},
  volume={618},
  number={7966},
  pages={721--726},
  year={2023},
  publisher={Nature Publishing Group UK London}
}

@article{Cundiff_NP2018tri,
  title={Tri-comb spectroscopy},
  author={Lomsadze, Bachana and Smith, Brad C and Cundiff, Steven T},
  journal={Nature Photonics},
  volume={12},
  number={11},
  pages={676--680},
  year={2018},
  publisher={Nature Publishing Group UK London}
}

@article{JWPan_Nature2022free,
  title={Free-space dissemination of time and frequency with 10- 19 instability over 113 km},
  author={Shen, Qi and Guan, Jian-Yu and Ren, Ji-Gang and Zeng, Ting and Hou, Lei and Li, Min and Cao, Yuan and Han, Jin-Jian and Lian, Meng-Zhe and Chen, Yan-Wei and others},
  journal={Nature},
  volume={610},
  number={7933},
  pages={661--666},
  year={2022},
  publisher={Nature Publishing Group UK London}
}

@article{Newbury_Nature2022time,
  title={The time-programmable frequency comb and its use in quantum-limited ranging},
  author={Caldwell, Emily D and Sinclair, Laura C and Newbury, Nathan R and Deschenes, Jean-Daniel},
  journal={Nature},
  volume={610},
  number={7933},
  pages={667--673},
  year={2022},
  publisher={Nature Publishing Group UK London}
}

@article{Wu_Engineering2018,
  title={Dual-comb ranging},
  author={Zhu, Zebin and Wu, Guanhao},
  journal={Engineering},
  volume={4},
  number={6},
  pages={772--778},
  year={2018},
  publisher={Elsevier},
  doi={10.1016/j.eng.2018.10.002}
}

@article{Srinivasan_Nature2023kerr,
  title={Kerr-induced synchronization of a cavity soliton to an optical reference},
  author={Moille, Gr{\'e}gory and Stone, Jordan and Chojnacky, Michal and Shrestha, Rahul and Javid, Usman A and Menyuk, Curtis and Srinivasan, Kartik},
  journal={Nature},
  volume={624},
  number={7991},
  pages={267--274},
  year={2023},
  publisher={Nature Publishing Group UK London}
}

@article{Bao_NC2025nanometric,
  title={Nanometric dual-comb ranging using photon-level microcavity solitons},
  author={Wang, Zihao and Wang, Yifei and Shi, Baoqi and Sun, Wei and Yang, Changxi and Liu, Junqiu and Bao, Chengying},
  journal={Nature Communications},
  volume={16},
  number={1},
  pages={6853},
  year={2025},
  publisher={Nature Publishing Group UK London}
}

@article{Bao_PRX2025rhythmic,
  title={Rhythmic soliton interactions for integrated dual-microcomb spectroscopy},
  author={Wang, Zihao and Wang, Yifei and Shi, Baoqi and Shen, Chen and Sun, Wei and Ding, Yulei and Yang, Changxi and Liu, Junqiu and Bao, Chengying},
  journal={Phys. Rev. X},
  volume={15},
  number={1},
  pages={011061},
  year={2025},
  publisher={APS}
}

@article{Vahala_Optica2019microresonator,
  title={Microresonator soliton dual-comb imaging},
  author={Bao, Chengying and Suh, Myoung-Gyun and Vahala, Kerry},
  journal={Optica},
  volume={6},
  number={9},
  pages={1110--1116},
  year={2019},
  publisher={Optical Society of America}
}

@article{Yi_NP2025microcavity,
  title={Microcavity Kerr optical frequency division with integrated SiN photonics},
  author={Sun, Shuman and Harrington, Mark W and Tabatabaei, Fatemehsadat and Hanifi, Samin and Liu, Kaikai and Wang, Jiawei and Wang, Beichen and Yang, Zijiao and Liu, Ruxuan and Morgan, Jesse S and others},
  journal={Nature Photonics},
  volume={19},
  pages={637--642},
  year={2025},
  publisher={Nature Publishing Group}
}

@article{wang2020long,
  title={Long-distance ranging with high precision using a soliton microcomb},
  author={Wang, Jindong and Lu, Zhizhou and Wang, Weiqiang and Zhang, Fumin and Chen, Jiawei and Wang, Yang and Zheng, Jihui and Chu, Sai T and Zhao, Wei and Little, Brent E and others},
  journal={Photonics Research},
  volume={8},
  number={12},
  pages={1964--1972},
  year={2020},
  publisher={Chinese Laser Press and Optical Society of America}
}

@article{jang2021nanometric,
  title={Nanometric precision distance metrology via hybrid spectrally resolved and homodyne interferometry in a single soliton frequency microcomb},
  author={Jang, Yoon-Soo and Liu, Hao and Yang, Jinghui and Yu, Mingbin and Kwong, Dim-Lee and Wong, Chee Wei},
  journal={Phys. Rev. Lett.},
  volume={126},
  number={2},
  pages={023903},
  year={2021},
  publisher={APS}
}

@article{jang2025approaching,
  title={Approaching the Quantum-Limited Precision in Frequency-Comb-Based Spectral Interferometric Ranging},
  author={Jang, Yoon-Soo and Ahn, Heulbi and Eom, Sunghoon and Park, Jungjae and Jin, Jonghan},
  journal={Laser \& Photonics Reviews},
  volume={19},
  number={11},
  pages={2401995},
  year={2025},
  publisher={Wiley Online Library}
}

@article{Newbury_OE2010sensitivity,
  title={Sensitivity of coherent dual-comb spectroscopy},
  author={Newbury, Nathan R and Coddington, Ian and Swann, William},
  journal={Opt. Express},
  volume={18},
  number={8},
  pages={7929--7945},
  year={2010},
  publisher={Optical Society of America}
}

@article{Picque_Nature2024near,
  title={Near-ultraviolet photon-counting dual-comb spectroscopy},
  author={Xu, Bingxin and Chen, Zaijun and H{\"a}nsch, Theodor W and Picqu{\'e}, Nathalie},
  journal={Nature},
  volume={627},
  number={8003},
  pages={289--294},
  year={2024},
  publisher={Nature Publishing Group UK London}
}

@article{Picque_NP2021dual,
  title={Dual-comb hyperspectral digital holography},
  author={Vicentini, Edoardo and Wang, Zhenhai and Van Gasse, Kasper and H{\"a}nsch, Theodor W and Picqu{\'e}, Nathalie},
  journal={Nature Photonics},
  volume={15},
  number={12},
  pages={890--894},
  year={2021},
  publisher={Nature Publishing Group UK London}
}

@article{Bao_eLight2026photonic,
  title={Photonic timing-engineered solitons for dual-microcomb metrology},
  author={Wang, Zihao and Li, Guoliang and Liu, Changrui and Hu, Yue and Zhong, Zeying and Yang, Changxi and Liu, Junqiu and Bao, Chengying},
  journal={eLight},
  volume={6},
  number={1},
  pages={31},
  year={2026},
  publisher={Springer}
}

@article{Kim_MST2013absolute,
  title={Absolute distance measurement by dual-comb interferometry with adjustable synthetic wavelength},
  author={Lee, Joohyung and Han, Seongheum and Lee, Keunwoo and Bae, Eundeok and Kim, Seungman and Lee, Sanghyun and Kim, Seung-Woo and Kim, Young-Jin},
  journal={Measurement Science and Technology},
  volume={24},
  number={4},
  pages={045201},
  year={2013},
  publisher={IOP Publishing}
}

@article{Diddams_Science2025squeezed,
  title={Squeezed dual-comb spectroscopy},
  author={Herman, Daniel I and Walsh, Mathieu and Kreider, Molly Kate and Lordi, Noah and Tsao, Eugene J and Lind, Alexander J and Heyrich, Matthew and Combes, Joshua and Genest, J{\'e}r{\^o}me and Diddams, Scott A},
  journal={Science},
  volume={387},
  number={6734},
  pages={653--658},
  year={2025},
  publisher={American Association for the Advancement of Science}
}

@article{Vahala_Science2024multimodality,
  title={Multimodality integrated microresonators using the Moir{\'e} speedup effect},
  author={Ji, Qing-Xin and Liu, Peng and Jin, Warren and Guo, Joel and Wu, Lue and Yuan, Zhiquan and Peters, Jonathan and Feshali, Avi and Paniccia, Mario and Bowers, John E and Vahala, Kerry},
  journal={Science},
  volume={383},
  number={6687},
  pages={1080--1083},
  year={2024},
  publisher={American Association for the Advancement of Science}
}

@article{Kippenberg_PRX2020formation,
  title={Formation and collision of multistability-enabled composite dissipative Kerr solitons},
  author={Weng, Wenle and Bouchand, Romain and Kippenberg, Tobias J},
  journal={Phys. Rev. X},
  volume={10},
  number={2},
  pages={021017},
  year={2020},
  publisher={APS}
}

@article{Picque_NRMP2026dual,
  title={Dual-comb spectroscopy},
  author={Picqu{\'e}, Nathalie and H{\"a}nsch, Theodor W},
  journal={Nature Reviews Methods Primers},
  volume={6},
  number={1},
  pages={36},
  year={2026},
  publisher={Nature Publishing Group UK, London}
}

@article{villares2014dual,
  title={Dual-comb spectroscopy based on quantum-cascade-laser frequency combs},
  author={Villares, Gustavo and Hugi, Andreas and Blaser, St{\'e}phane and Faist, J{\'e}r{\^o}me},
  journal={Nature Communications},
  volume={5},
  number={1},
  pages={5192},
  year={2014},
  publisher={Nature Publishing Group},
  doi={10.1038/ncomms6192}
}

@article{Newbury_NP2013optical,
  title={Optical two-way time and frequency transfer over free space},
  author={Giorgetta, Fabrizio R and Swann, William C and Sinclair, Laura C and Baumann, Esther and Coddington, Ian and Newbury, Nathan R},
  journal={Nature Photonics},
  volume={7},
  number={6},
  pages={434--438},
  year={2013},
  publisher={Nature Publishing Group UK, London}
}

@article{Marandi_Nature2026topological,
  title={Topological soliton frequency comb in nanophotonic lithium niobate},
  author={Englebert, Nicolas and Gray, Robert M and Ledezma, Luis and Sekine, Ryoto and Zacharias, Thomas and Ramesh, Rithvik and Gutierrez, Benjamin K and Parra-Rivas, Pedro and Marandi, Alireza},
  journal={Nature},
  volume={652},
  pages={76-81},
  year={2026},
  publisher={Nature Publishing Group UK, London}
}

@article{Schwarz_Nature2024nozaki,
  title={Nozaki--Bekki solitons in semiconductor lasers},
  author={Opa{\v{c}}ak, Nikola and Kazakov, Dmitry and Columbo, Lorenzo L and Beiser, Maximilian and Letsou, Theodore P and Pilat, Florian and Brambilla, Massimo and Prati, Franco and Piccardo, Marco and Capasso, Federico and Schwarz, Benedikt},
  journal={Nature},
  volume={625},
  number={7996},
  pages={685--690},
  year={2024},
  publisher={Nature Publishing Group UK, London}
}

@article{Vladar_NE2018metrology,
  title={Metrology for the next generation of semiconductor devices},
  author={Orji, Ndubuisi G and Badaroglu, Mustafa and Barnes, Bryan M and Beitia, Carlos and Bunday, Benjamin D and Celano, Umberto and Kline, Regis J and Neisser, Mark and Obeng, Yaw and Vladar, AE},
  journal={Nature Electronics},
  volume={1},
  number={10},
  pages={532--547},
  year={2018},
  publisher={Nature Publishing Group UK, London}
}

@article{Mooij2006SuperconductingNA,
  author  = {Mooij, J. E. and Nazarov, Yu. V.},
  title   = {Superconducting nanowires as quantum phase-slip junctions},
  journal = {Nature Physics},
  volume  = {2},
  number  = {3},
  pages   = {169--172},
  year    = {2006},
  doi     = {10.1038/nphys234}
}

@article{Papp_NP2026wide,
  title={Wide-band millimetre-wave synthesizer using microresonator-soliton photomixing},
  author={Zang, Jizhao and Briles, Travis C and Morgan, Jesse S and Beling, Andreas and Papp, Scott B},
  journal={Nature Photonics},
  pages={1--8},
  year={2026},
  publisher={Nature Publishing Group UK, London}
}

@article{Vahala_Optica2020interleaved,
  title={Interleaved difference-frequency generation for microcomb spectral densification in the mid-infrared},
  author={Bao, Chengying and Yuan, Zhiquan and Wang, Heming and Wu, Lue and Shen, Boqiang and Sung, Keeyoon and Leifer, Stephanie and Lin, Qiang and Vahala, Kerry},
  journal={Optica},
  volume={7},
  number={4},
  pages={309--315},
  year={2020},
  publisher={Optical Society of America}
}

@article{Zhang_PRX2025entangled,
  title={Entangled dual-comb spectroscopy},
  author={Hariri, Abdulkarim and Liu, Shuai and Shi, Haowei and Zhuang, Quntao and Fan, Xudong and Zhang, Zheshen},
  journal={Phys. Rev. X},
  volume={15},
  number={4},
  pages={041009},
  year={2025},
  publisher={APS}
}

@book{Bevington1969,
  author    = {Bevington, Philip R.},
  title     = {Data Reduction and Error Analysis for the Physical Sciences},
  publisher = {McGraw-Hill},
  address   = {New York},
  year      = {1969}
}

@article{maeng2012uncertainty,
  title={Uncertainty improvement of geometrical thickness and refractive index measurement of a silicon wafer using a femtosecond pulse laser},
  author={Maeng, Saerom and Park, Jungjae and Byungsung, O and Jin, Jonghan},
  journal={Opt. Express},
  volume={20},
  number={11},
  pages={12184},
  year={2012}
}

@article{berg2012many,
  title={{Many-Wavelength} Interferometry with Thousands of Lasers for Absolute Distance Measurement},
  author={van den Berg, S. A. and Persijn, Stefan T. and Kok, Gertjan and Zeitouny, M. G. and Bhattacharya, Nandini},
  journal={Phys. Rev. Lett.},
  volume={108},
  number={18},
  pages={183901},
  year={2012}
}

@article{jang2022comb,
  title={Comb-mode resolved spectral domain interferometer enabled by a broadband electro-optic frequency comb},
  author={Jang, Yoon‐Soo and Park, Jungjae and Jin, Jonghan},
  journal={Photonics Research},
  volume={11},
  number={1},
  pages={72},
  year={2022}
}

@article{wang2025cross,
  title={Cross dual-microcomb dispersion interferometry ranging},
  author={Wang, Yang and Wang, Jindong and Huang, Jingsheng and Wang, Weiqiang and Huang, Long and Shao, Wen and Cheng, Minhui and Little, Brent E. and Chu, Sai Tak and Zhao, Wei and Zhang, Wenfu},
  journal={Science Advances},
  volume={11},
  number={33},
  pages={eadt4252},
  year={2025}
}

@article{niu2022arbitrary,
  title={Arbitrary distance measurement without dead zone by chirped pulse spectrally interferometry using a femtosecond optical frequency comb},
  author={Niu, Qiong and Zheng, Jihui and Cheng, Xingrui and Liu, Junchen and Jia, Linhua and Ni, Lingman and Nian, Ju and Zhang, Fumin and Qu, Xinghua},
  journal={Opt. Express},
  volume={30},
  number={19},
  pages={35029},
  year={2022}
}

@article{wang2026strategy,
  title={Strategy: China’s ALMIDA is pushing atomic-level manufacturing in optics},
  author={Wang, Jingyao and Zhang, Xuejun},
  journal={eLight},
  volume={6},
  number={1},
  pages={32},
  year={2026},
  publisher={Springer}
}

@inproceedings{Camenzind_CLEO2024shot,
  title={Shot-Noise Limited Interferometry of a Dual-Comb Supercontinuum Source Generated from a Single {ANDi} Fiber},
  author={Camenzind, S. L. and Rampur, A. and Sierro, B. and Willenberg, B. and Heidt, A. M. and Keller, U. and Phillips, C. R.},
  booktitle={CLEO 2024},
  pages={SF3O.4},
  year={2024},
  publisher={Optica Publishing Group},
  doi={10.1364/CLEO_SI.2024.SF3O.4}
}


\end{document}